\documentclass[aps,prl,twocolumn,superscriptaddress,longbibliography]{revtex4-1}
\RequirePackage[mathlines]{lineno}
\usepackage{amssymb}
\usepackage{amsmath}
\usepackage{graphicx}
\usepackage[usenames,dvipsnames]{xcolor}
\definecolor{goodgreen}{rgb}{0.1,0.5,0}
\definecolor{goodred}{rgb}{0.7,0,0}
\usepackage[colorlinks,urlcolor=goodgreen,citecolor=blue,linkcolor=goodred]{hyperref}

\setpagewiselinenumbers
\modulolinenumbers[5]

\begin{document}

\title{Dynamical Phase Diagram for Laser-Driven Lattices: Scaling Laws from a Dimensionless Hierarchy}

\author{V. Nam Do}
\email{nam.dovan@phenikaa-uni.edu.vn}
\author{H. Minh Lam}
\affiliation{Phenikaa Institute for Advanced Study (PIAS), A9 Building,
Phenikaa University, Hanoi 12116, Vietnam}

\begin{abstract}
We establish a hierarchy of three dimensionless parameters $(\eta,\xi,\zeta)$ that organizes laser-driven lattice dynamics into a six-regime dynamical phase diagram, with two falsifiable scaling laws. In Regime~II ($\eta>1$, $\xi<1$), the post-pulse coherence is asymptotically restored as $\zeta\to0$: the coherence-amplitude deficit $\mathcal{D}$ and residual phase $\Phi$ both scale as $\mathcal{O}(\zeta)$, with an operator-norm bound independent of system size for nearest-neighbor tight-binding Hamiltonians. In Regime~III ($\eta<1$, $\xi>1$), the characteristic post-pulse frequency follows the Van~Hove scaling $\Omega_{\mathrm{vH}}/\omega_L=c_{\mathrm{lattice}}\zeta$, verified numerically within $8.1\%$ over nearly one decade in $\zeta$. In direct analogy with NMR free-induction decay, this field-independent frequency is a spectroscopic probe of the intrinsic hopping scale $t_0$. A structural correspondence with molecular strong-field parameters further shows why the Keldysh parameter alone does not encode the full scale hierarchy, without implying identical dynamics in molecular and periodic systems.
\end{abstract}

\maketitle

\textit{Introduction.---}
Nonlinear optical phenomena driven by intense laser fields are universal across all phases of matter, including gases, crystalline and amorphous solids, and liquids~\cite{Ghimire2011NatPhys,Golde2008PRB,Vampa2014PRL,Vampa2015PRB,Luu2015Nature,Wu2015BlochHHG,Keldysh1965,Corkum1993PRL,Ghimire2019NatPhys,JimenezGalan2023NatCommun}. Dimensionless parameters have long been used to organize this landscape: the Keldysh parameter $\gamma$ distinguishes tunneling from multiphoton ionization in gases~\cite{Keldysh1965} and analogous ratios have been introduced for solids~\cite{Vampa2015PRB,Ghimire2019NatPhys}. However, a single parameter captures only one combination of the relevant energy scales. Two specific gaps remain open: \textit{experimentally}, no organizing hierarchy identifies, prior to calculation, which combination of material parameters, laser frequency, and field intensity places the system in a given dynamical regime, or predicts what the post-pulse state will be; and \textit{theoretically}, no principled criterion identifies which representation --- Bloch, Houston, or Volkov --- is best suited for a given parameter point, leaving this as an \textit{ad hoc} decision~\cite{Krieger1986Houston,Wu2015BlochHHG,Vampa2014PRL,Vampa2015PRB,Covington2017Volkov,Kidd2018Volkov}. Closing both gaps requires a framework richer than a single dimensionless ratio.

Here we address these questions by constructing an energy--space--time scaled hierarchy for laser-driven lattices. We use the single-particle density operator $\hat{\rho}(t)$ and its matrix elements $\rho_{ij}(t)$ in a localized orbital basis to track real-space populations and intersite coherences. For a nearest-neighbor tight-binding model with hopping energy $t_0$, characteristic inter-site distance $a$, and a driving field of amplitude $E_0$ and frequency $\omega_L$, three fundamental energy scales are involved: the hopping energy $t_0$, the field-induced potential-energy variation $eE_0a$ across one inter-site distance, and the photon energy $\hbar\omega_L$. Their ratios define
\begin{equation}
\eta=\frac{eE_0a}{t_0},\qquad
\xi=\frac{eE_0a}{\hbar\omega_L},\qquad
\zeta=\frac{t_0}{\hbar\omega_L},
\label{eq:params_intro}
\end{equation}
which obey the exact relation $\xi=\eta\zeta$.

Although only two of these parameters are independent, retaining all three makes their complementary physical roles explicit. The parameter $\eta$ compares the field-induced potential-energy variation across a lattice spacing with the hopping energy, and therefore characterizes the energy hierarchy between the field and the intrinsic lattice dynamics. The parameter $\xi=\omega_B/\omega_L$, where $\omega_B=eE_0a/\hbar$ is the characteristic Bloch-frequency scale, compares the field-driven and optical frequency scales. Equivalently, by defining a field-induced characteristic length $\Delta r_F\equiv eE_0a^2/\hbar\omega_L$, $\xi$ is interpreted as $\Delta r_F/a$, the ratio of this length to the inter-site distance. This is a characteristic scale, not the actual real-space displacement of an electron. Finally, $\zeta$ compares the optical timescale $\tau_L=1/\omega_L$ with the intrinsic hopping timescale $\tau_0=\hbar/t_0$, so that $\zeta=\tau_L/\tau_0$. It thus characterizes the temporal hierarchy between the driving field and the intrinsic lattice dynamics.

\begin{figure}[t]
\centering
\includegraphics[trim={7.4cm 0cm 7cm 0.1cm}, clip, width=\linewidth]{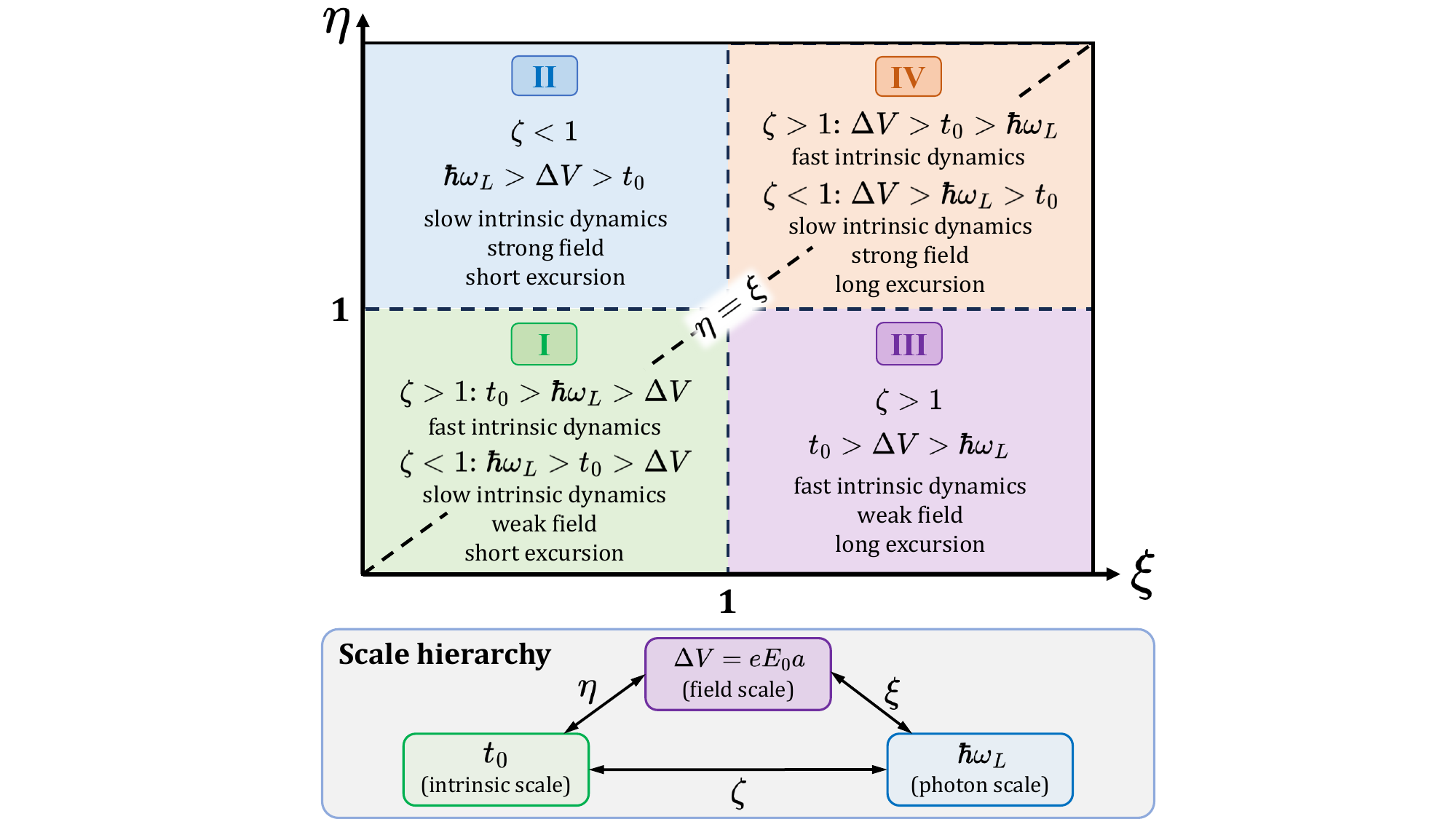}
\caption{Dynamical phase diagram in the $(\eta,\xi)$ plane.
The boundaries $\eta=1$ and $\xi=1$ define four primary sectors. The additional crossover condition $\zeta=1$, equivalent to $\xi=\eta$, splits the sectors with $\eta,\xi<1$ and $\eta,\xi>1$, yielding six scale-defined regimes in total. The dominant hierarchy among the field-induced energy, characteristic length, and optical and intrinsic timescales is indicated in each regime.}
\label{Figure_1}
\end{figure}

These three complementary comparisons define a dynamical phase diagram in the $(\eta,\xi)$ plane. The crossover conditions $\eta=1$, $\xi=1$, and $\zeta=1$ partition the positive parameter plane into six scale-defined regimes (Fig.~\ref{Figure_1}). Since $\zeta=\xi/\eta$, the third condition appears as the diagonal $\xi=\eta$ in this plane. The boundaries mark order-of-magnitude crossovers between competing physical scales; they do not represent sharp phase transitions. Nor do the three ratios alone determine every detail of the dynamics: identical dimensionless trajectories also require the same dimensionless Hamiltonian, driving protocol, and dimensionless initial state. The phase diagram should therefore be understood as a predictive map of the dominant scale hierarchy, rather than as an unrestricted claim of universality.

This hierarchy has two central dynamical consequences. In Regime~II ($\eta>1$, $\xi<1$), the post-pulse coherence is asymptotically restored, with a deviation bounded by $\mathcal{O}(\zeta)$ independently of system size. In Regime~III ($\eta<1$, $\xi>1$), the post-pulse dynamics is governed by the lattice band structure, producing a Van~Hove frequency scale in direct analogy with NMR free-induction decay. Both consequences are derived and verified numerically below.

We test the hierarchy in a single-particle nearest-neighbor model on a two-dimensional bipartite hexagonal lattice, driven by a finite pulse $\mathbf{E}(t)=E_0\sin^2[\omega_Lt/(2N_c)]
\hat{\boldsymbol{\epsilon}}(\omega_Lt)$, where $N_c$ is the
number of optical cycles and $\hat{\boldsymbol{\epsilon}}$ specifies the polarization.

\begin{figure*}[t]
\centering
\includegraphics[trim={0cm 5.5cm 0cm 5cm}, clip,
width=\linewidth]{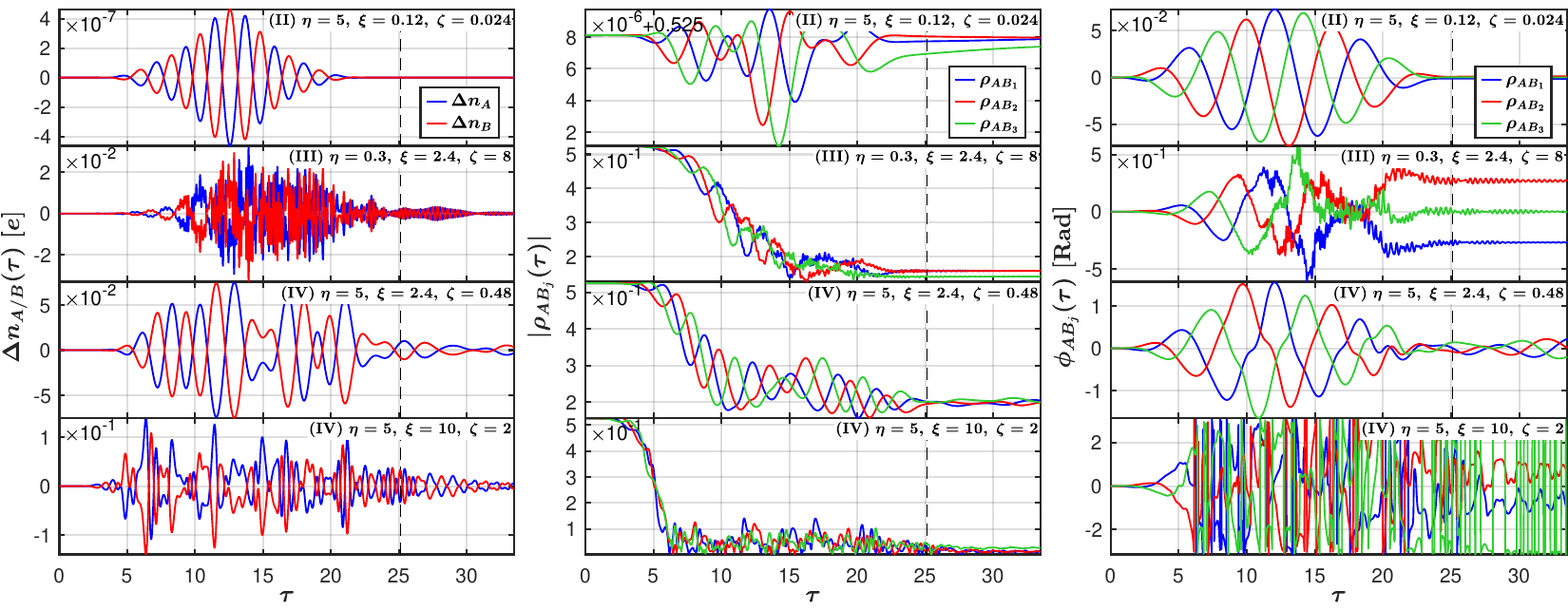}
\caption{Representative electron dynamics in four of the six
scale-defined regimes. Left, central, and right columns show sublattice population difference $\Delta n_{A/B}(\tau)$, coherence magnitudes $\lvert\rho_{AB_j}(\tau)\rvert$ ($j=1,2,3$), and coherence phases $\phi_{AB_j}(\tau)$; dashed line: end of pulse.}
\label{Figure_2}
\end{figure*}

\textit{Controlling parameters and dynamical phase diagram.---}
Introducing dimensionless time $\tau=\omega_Lt$ and measuring energies in units of $t_0$, the time-dependent Schr\"odinger equation becomes
\begin{equation}
i\partial_\tau|\psi\rangle =\zeta\left[
\hat{\widetilde H}_0+
\eta\hat{\widetilde H}_{\mathrm{field}}(\tau)
\right]|\psi\rangle,
\label{eq:tdse}
\end{equation}
where $\hat{\widetilde H}_0$ and $\hat{\widetilde H}_{\mathrm{field}}$ are dimensionless, with the field term normalized by $eE_0a$. This form confirms that the dynamics within a given dimensionless Hamiltonian family is controlled by $\eta$ and $\zeta$, or equivalently by $\eta$ and $\xi=\eta\zeta$, as stated in the Introduction. For the initial condition, we take the one-particle density matrix to be the zero-temperature Fermi projector, $\hat{\rho}(0)=\Theta(E_F-\hat H_0)$. The detailed dynamics within each regime still depends on the dimensionless Hamiltonian, pulse shape and duration, polarization, and initial state.

\textit{Predictions from the scale hierarchy.---}
The phase diagram yields two principal predictions before the time-dependent dynamics is calculated. In Regime~II ($\eta>1$, $\xi<1$), the field-induced energy scale exceeds the hopping energy, whereas the field-induced characteristic length remains smaller than the inter-site distance. Since $\zeta=\xi/\eta<1$ in this sector, the hopping term is perturbative relative to the field term. Write the evolution in the interaction picture of the field-only propagator $U_{\mathrm{F}}(\tau)$. For a pulse with zero net vector-potential change, $U_{\mathrm{F}}(\tau_p)=\mathbb{I}$ at the pulse end. A Duhamel estimate then gives
\begin{equation}
\|\hat{\rho}(\tau_p)-\hat{\rho}(0)\|\leq 2\zeta\tau_p\|\hat{\widetilde H}_0\|,
\label{eq:rev_bound_main}
\end{equation}
for the one-particle density operator, with the operator norm used throughout. For a finite-coordination nearest-neighbor Hamiltonian with bounded hopping amplitudes, $\|\hat{\widetilde H}_0\|$ is bounded independently of system size; its value can, however, depend on coordination and bandwidth. Since the initial Fermi projector satisfies $[\hat{\rho}(0),\hat H_0]=0$ and $\|\hat{\rho}(0)\|=1$, the subsequent field-free evolution preserves the same bound relative to $\hat{\rho}(0)$ over any post-pulse observation window. Consequently, each matrix element obeys the same $\mathcal{O}(\zeta)$ estimate. The coherence-amplitude deficit $\mathcal{D}\equiv|\rho_{ij}(0)|-\langle\,|\rho_{ij}|\,\rangle_\infty$ therefore scales as $\mathcal{D}=\mathcal{O}(\zeta)$. The residual phase $\Phi\equiv\langle\mathrm{Arg}[\rho_{ij}]\rangle_\infty$ also scales as $\mathcal{O}(\zeta)$ provided the reference coherence is nonzero and the phase is followed on a continuous branch; the prefactor then depends on the magnitude of that reference coherence. These conditions specify the content and scope of the reversibility law. In Regime~III ($\eta<1$, $\xi>1$), the constraint $\zeta=\xi/\eta$ guarantees $\zeta>1$. After the pulse, the density operator evolves under the field-free Hamiltonian. For a bipartite nearest-neighbor lattice with $E_\pm(\mathbf{k})=\pm t_0g(\mathbf{k})$, the interband transition frequencies satisfy
\begin{equation}
\frac{\omega_{+-}(\mathbf{k})}{\omega_L}=\frac{E_+(\mathbf{k})-E_-(\mathbf{k})}{\hbar\omega_L}=2\zeta g(\mathbf{k}).
\label{eq:freq_general}
\end{equation}
The transition-frequency density has a Van~Hove singularity at a saddle point $\mathbf{k}_j^*$ where $\nabla_{\mathbf{k}}g=0$. A corresponding singular feature appears in a coherence spectrum only when the relevant complex spectral weight is smooth and nonzero at that saddle; contributions from different saddles may also interfere. Under these conditions, the characteristic frequency is
\begin{equation}
\frac{\Omega_{\mathrm{vH}}}{\omega_L}=2g^*\zeta\equiv c_{\mathrm{lattice}}\zeta,
\label{eq:vH_general}
\end{equation}
where $g^*=g(\mathbf{k}_j^*)$ and the coefficient depends on lattice geometry. For the hexagonal nearest-neighbor model considered here, $g^*=1$ and $c_{\mathrm{lattice}}=2$. The phase diagram identifies Regime~III as the sector in which this prediction is expected within the present model and pulse protocol; the inequalities alone do not guarantee a nonzero saddle-point weight for an arbitrary initial state or drive. In Regime~IV, the stronger field-induced coupling can broaden or shift the post-pulse spectral feature, as examined below.

\textit{Regime-resolved dynamics and verification.---}
Figure~\ref{Figure_2} shows representative real-space dynamics in four of the six regimes (II, III, IV-a, and IV-b); the remaining regimes are covered in the Supplemental Material. We characterize the post-pulse coherence by $\mathcal{D}$ and $\Phi$ defined above; averaging conventions are given in the Supplemental Material, where the regime-by-regime values are also compiled.

\begin{figure}[t]
    \centering
    \includegraphics[trim={0.7cm 6cm 0cm 6cm}, clip, width=\linewidth]{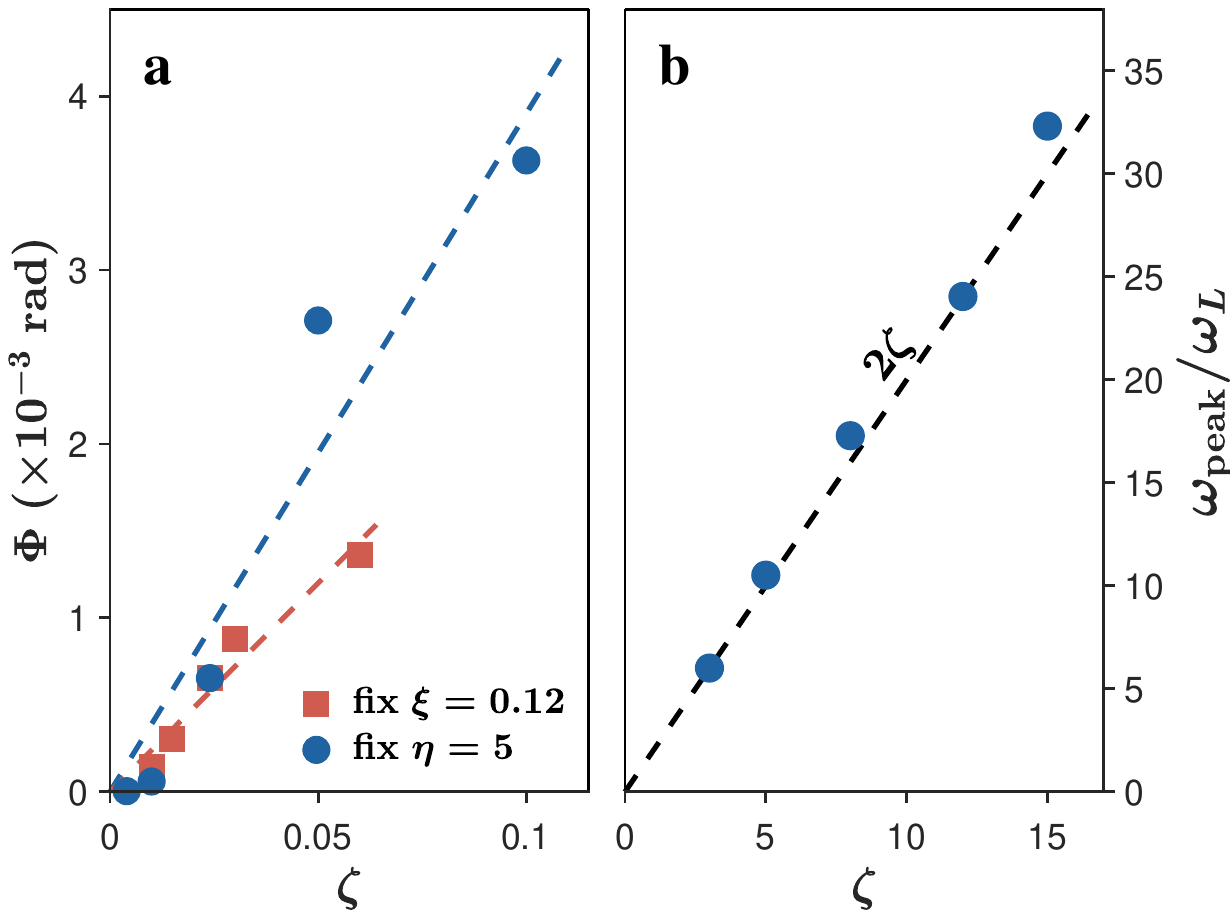}
    \caption{Numerical verification of the two scaling laws.
(a)~Reversibility law: phase deviation $\Phi$ versus $\zeta$ for two Regime~II scenarios (circles: fix $\eta=5$; squares: fix $\xi=0.12$); dashed lines are linear fits through the origin ($R^2>0.92$). (b)~Van~Hove law: measured $\omega_\mathrm{peak}/\omega_L$ versus $\zeta$ at five Regime~III points; dashed line is the prediction $2\zeta$, agreement within $8.1\%$.}
    \label{fig:scaling}
\end{figure}

\textit{Reversibility law.---}
For the representative Regime~II point $(\eta,\xi,\zeta)=(5,0.12,0.024)$, the coherence magnitudes return close to their initial values after the pulse, with $\mathcal{D}<10^{-4}$ and a phase deviation consistent with zero at the numerical resolution. To test the predicted $\mathcal{O}(\zeta)$ scaling directly, we vary $\zeta$ across two independent scenarios while keeping all points in Regime~II (Fig.~\ref{fig:scaling}a): Scenario~1 fixes $\eta=5$ and varies $\zeta$ from $0.004$ to $0.100$; Scenario~2 fixes $\xi=0.12$ and varies $\zeta$ from $0.010$ to $0.060$. In both cases the post-pulse phase deviation $\Phi$ scales linearly with $\zeta$ (linear fits through the origin give $R^2>0.92$), consistent with $\Phi=\mathcal{O}(\zeta)$ as predicted by the Duhamel bound~(\ref{eq:rev_bound_main}). The amplitude deficit $\mathcal{D}$ remains below numerical resolution at these parameter values, consistent with the bound but not independently fit. The scaling exponent, not the prefactor, is the falsifiable prediction. The mild deviation at $\zeta=0.100$ in Scenario~1 ($\xi=0.50$) reflects the asymptotic nature of the bound: the point remains in Regime~II but is no longer deep in the perturbative limit.

\textit{Van~Hove scaling law.---}
For the representative Regime~III point $(\eta,\xi,\zeta)=(0.3,2.4,8)$, the post-pulse coherence is substantially depleted, with $\mathcal{D}=0.366$, and its mean phase offset is $\Phi=-0.269$~rad. The peak extracted from the post-pulse Fourier analysis occurs at $\omega_{\mathrm{peak}}/\omega_L=17.3$, compared with the prediction $2\zeta=16$, a deviation of $8.1\%$. This is consistent with the hexagonal-lattice Van~Hove scale. The contrast with Regime~IV-b, $(\eta,\xi,\zeta)=(5,10,2)$, illustrates the role of $\eta$: despite $\xi>1$ and $\zeta>1$, strong field-induced Bloch motion broadens the spectrum and shifts the extracted peak to $\omega_{\mathrm{peak}}=4.5\,\omega_L$, compared with $2\zeta\omega_L=4\,\omega_L$. These comparisons support the regime-specific prediction for the present model; they do not establish that the three inequalities alone guarantee a sharp peak for arbitrary lattices, pulses, or initial states. To test the scaling beyond a single parameter point, we extract $\omega_{\mathrm{peak}}/\omega_L$ at five distinct $(\eta,\xi)$ points in Regime~III spanning $\zeta=3$ to $15$ (Table~\ref{Tab_scaling} and Fig.~\ref{fig:scaling}b). The measured values follow the predicted line $2\zeta$ within $8.1\%$, and agree to the same accuracy whether extracted from $|\rho_{AB}(t)|$, $\mathrm{Re}[\rho_{AB}(t)]$, or $\mathrm{Im}[\rho_{AB}(t)]$, consistent with the saddle-point argument applied to the full complex coherence.

\begin{table}[b]
\caption{\label{Tab_scaling} Post-pulse peak frequencies at five Regime~III points; predicted scale $2\zeta$; deviations below $8.1\%$.}
\begin{ruledtabular}
\begin{tabular}{lcccccc}
Point & $\eta$ & $\xi$ & $\zeta$ & $2\zeta$ (pred.) & $\omega_\mathrm{peak}/\omega_L$ & Dev.\ (\%) \\
\hline
A1 & 0.5 & 1.5 &  3 &  6.0 &  6.01 & 0.2 \\ A2 & 0.4 & 2.0 &  5 & 10.0 & 10.52 & 5.2 \\ A3 & 0.3 & 2.4 &  8 & 16.0 & 17.29 & 8.1 \\ A4 & 0.2 & 2.4 & 12 & 24.0 & 24.05 & 0.2 \\ A5 & 0.3 & 4.5 & 15 & 30.0 & 32.32 & 7.7 \\
\end{tabular}
\end{ruledtabular}
\end{table}

\begin{figure}[t]
    \centering
    \includegraphics[trim={1.2cm 0.1cm 1.1cm 0.8cm}, clip, width=\linewidth]{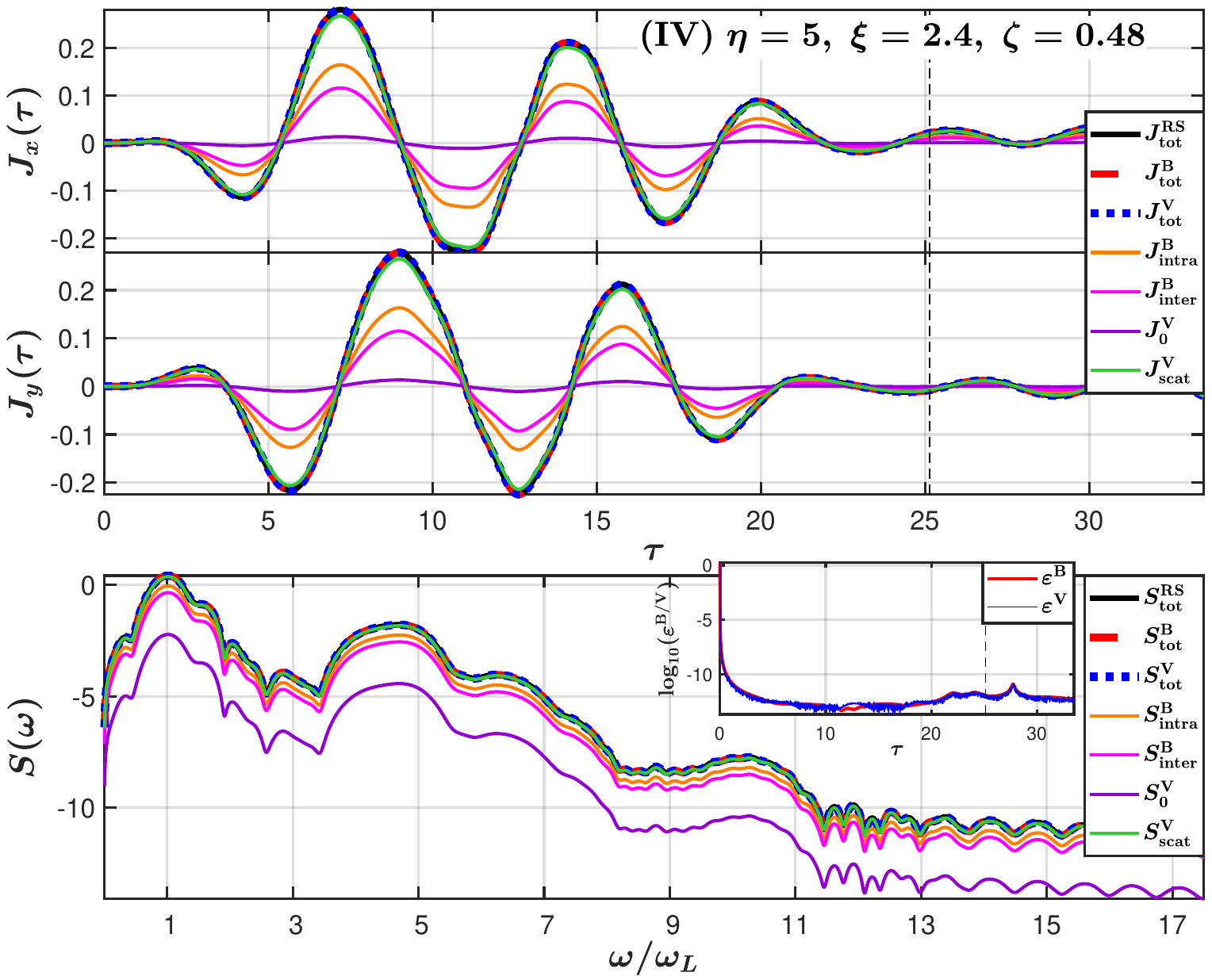}
    \caption{Electric current and HHG spectra reconstructed in the Bloch and Volkov representations from the same real-space density matrix within the tight-binding model.}
    \label{Figure_3}
\end{figure}

\textit{Dual representations and invariant observables.---}
The scale hierarchy also guides the choice of representation. From the dimensionless equation of motion~(\ref{eq:tdse}), $\eta$ controls the relative weight of the field term: a Bloch basis is natural when the hopping dominates ($\eta\ll1$), whereas a Volkov-based basis provides a useful starting point when the field energy dominates ($\eta\gg1$). The parameter $\zeta$ then sets the overall rate of phase accumulation, reinforcing the Volkov picture when $\zeta\ll1$ (slow intrinsic dynamics) and the Bloch picture when $\zeta\gg1$ (fast intrinsic dynamics). This is a practical criterion, not a general convergence theorem: numerical accuracy must still be checked for the chosen basis and truncation. The two representations organize the current into different channels, such as intraband and interband contributions in the Bloch picture~\cite{Wu2015BlochHHG,Krieger1986Houston}, and free-drift and lattice-scattering contributions in the Volkov picture~\cite{Covington2017Volkov,Kidd2018Volkov,Chinzei2020PRR}. Such channel weights are representation-dependent and should not, by themselves, be interpreted as invariant physical mechanisms~\cite{Xin2026DifferentBases}.

The real-space density matrix $\hat\rho(t)$, defined in the site-orbital basis, provides a common reference for comparing the two descriptions~\cite{Osika2017PRX,Brown2024RealSpaceDephasing}. The Volkov representation, formulated in continuous real space, must be projected back onto the tight-binding subspace before invariant observables can be evaluated. Figure~\ref{Figure_3} confirms the numerical consistency of the two approaches: the total current and HHG spectra agree to double-precision accuracy ($\varepsilon^{\mathrm{B/V}}\leq10^{-12}$) for the parameters considered. Nevertheless, the Bloch decomposition assigns comparable weights to intra- and interband channels, whereas the Volkov decomposition assigns more than $95\%$ to lattice scattering. This contrast illustrates why representation-dependent channel decompositions cannot, by themselves, establish distinct underlying physical processes. Further implementation details and results for the other regimes are provided in the Supplemental Material.

\textit{Discussion.---}
The phase diagram reframes laser-driven lattice dynamics as a competition among three independently tunable energy scales: the field-induced energy $eE_0a$, the hopping energy $t_0$, and the photon energy $\hbar\omega_L$. Because these regimes are determined by $(\eta,\xi,\zeta)$ alone, the diagram is a predictive tool rather than a descriptive one. The Van~Hove frequency in Regime~III provides a concrete illustration: in direct analogy with NMR, where the Larmor frequency is measured to infer the local field, here $\Omega_{\mathrm{vH}}$ is \emph{predicted} from $\zeta$ and $c_{\mathrm{lattice}}$ alone, so measuring the post-pulse oscillation frequency directly yields $t_0$ --- operative exclusively in the window $\eta<1$, $\xi>1$ identified by the phase diagram. The analogy is structural: both NMR and the Van~Hove signal exploit coherent free evolution as a spectroscopic probe, while the underlying physics --- spin precession versus interband coherence --- differs entirely.

A structural extension to molecular strong-field physics can be formulated by introducing a characteristic molecular length $r_0$ and ionization potential $I_p$, and defining $\eta_g=eE_0r_0/I_p$, $\xi_g=eE_0r_0/(\hbar\omega_L)$, and $\zeta_g=I_p/(\hbar\omega_L)$, so that $\xi_g=\eta_g\zeta_g$. Under the scale correspondence $r_0\leftrightarrow a$ and $I_p\leftrightarrow t_0$, these ratios mirror the solid-state hierarchy. The Keldysh parameter can then be written as
\begin{equation}
\gamma=\frac{\kappa}{\xi_g},\qquad \kappa=\sqrt{\frac{2mr_0^2}{\hbar^2}I_p},
\label{eq:keldysh_map}
\end{equation}
where $\kappa$ is fixed by the chosen molecular length and binding energy. Thus $\gamma$ specifies one combination of the scale ratios but does not, by itself, determine $\zeta_g$. Systems with the same $\gamma$ can therefore have different values of $\zeta_g$ and occupy different locations in the two-dimensional scale map. This observation motivates a multi-parameter classification beyond the Keldysh parameter. The scale map introduced here may generalize beyond periodic lattices, but it does not imply identical scaling laws. The continuum, bound-state, ionization, and recollision physics of a molecule~\cite{Corkum1993PRL,Lewenstein1994PRA} differ from the band and intersite-coherence dynamics of a lattice~\cite{Vampa2015Linking}. Demonstrating molecular scaling laws requires an explicit molecular Hamiltonian and a separate dynamical analysis.

\textit{Conclusion.---}
We have introduced a three-scale hierarchy $(\eta,\xi,\zeta)$ and the associated six-regime dynamical phase diagram for laser-driven tight-binding lattices, from which two falsifiable laws emerge. In Regime~II ($\eta>1$, $\xi<1$), the post-pulse coherence approaches its initial value as $\zeta\to0$, with $\mathcal{D}=\mathcal{O}(\zeta)$ and $\Phi=\mathcal{O}(\zeta)$; the operator-norm bound is independent of system size for bounded nearest-neighbor Hamiltonians. The law is falsified if $\mathcal{D}$ does not scale linearly with $\zeta$ when $\zeta$ is reduced at fixed $\eta$ and $\xi<1$ throughout. In Regime~III ($\eta<1$, $\xi>1$), the characteristic post-pulse frequency obeys $\Omega_{\mathrm{vH}}/\omega_L=c_{\mathrm{lattice}}\zeta$, with $c_{\mathrm{lattice}}=2$ for the hexagonal model; verified within $8.1\%$ over one decade in $\zeta$. In direct analogy with NMR free-induction decay, this field-independent signal is a spectroscopic probe of $t_0$. The phase diagram also provides a principled criterion for representation choice, and the scale correspondence with molecular parameters shows why the Keldysh parameter alone cannot encode the full hierarchy. Whether the two laws have molecular counterparts remains an open question for explicit molecular models. More broadly, the three parameters $(\eta,\xi,\zeta)$ organize laser-driven lattice dynamics along three complementary physical dimensions --- energy, length, and time --- showing that the dynamical phase diagram is not merely a map of dimensionless ratios, but a physical classification grounded in the competing scales of the problem.

\begin{acknowledgments}
This work was supported by the National Foundation for Science and Technology Development (NAFOSTED) of Vietnam under Grant No.~103/10302/2026/1118.
\end{acknowledgments}

\bibliography{bibliography}

\end{document}